\documentclass[letterpaper,twocolumn,10pt]{article}
\PassOptionsToPackage{dvipsnames,table}{xcolor}
\PassOptionsToPackage{hyphens}{url}
\usepackage{usenix-2020-09}

\usepackage{amsmath,amssymb}
\usepackage{algorithm}
\usepackage{algpseudocode}
\usepackage{graphicx}
\usepackage{booktabs,array,tabularx,multirow,makecell}
\usepackage{listings}
\usepackage{xspace}
\usepackage{enumitem}
\usepackage{float}
\usepackage{setspace}
\usepackage{caption}
\usepackage{subcaption}
\usepackage[skins]{tcolorbox}
\usepackage{pifont}
\usepackage{placeins}
\usepackage{xurl}
\usepackage{tikz}
\usepackage{lstlinebgrd}

\hypersetup{hidelinks}

\makeatletter
\newcommand{\contractmark}{%
  \itshape\color{gray}\setlength{\fboxsep}{0pt}%
  \def\lst@alloverstyle##1{\colorbox{highlightcolor}{\strut##1}}}
\makeatother

\algrenewcommand{\algorithmicrequire}{\textbf{Input:}}
\algrenewcommand{\algorithmicensure}{\textbf{Output:}}

\definecolor{highlightcolor}{RGB}{255,240,180}

\DeclareRobustCommand{\circnum}[1]{%
  \tikz[baseline=(n.base)]{%
    \node[circle, fill=black, text=white,
          font=\normalfont\sffamily\bfseries,
          minimum size=1.2em, inner sep=0pt] (n) {#1};%
  }%
}

\newcommand{\beforecaption}{}
\newcommand{\aftercaption}{}
\newcommand{\mycaption}[3]{\beforecaption\caption{{#2} #3}\label{#1}\aftercaption}

\newcommand{\songlh}[1]{{\color{red} \sf (LH: #1)}}

\newcommand{\Tool}{RustRewind}

\newcommand{\boldparagraph}[1]{\vspace*{0.5ex}\noindent{\textbf{#1}}}

\newcommand{\eg}{\textit{e.g.}}

\newcommand{\code}[1]{\texttt{#1}}

\definecolor{rukleeCodeBg}{HTML}{F7F7F7}
\definecolor{rukleeKeyword}{HTML}{7040A0}
\definecolor{rukleeFunction}{HTML}{155A8A}
\definecolor{rukleeString}{HTML}{287A37}
\lstdefinelanguage{Rust}{
  sensitive=true,
  morekeywords={as,async,await,break,const,continue,crate,dyn,else,enum,extern,
    false,fn,for,if,impl,in,let,loop,match,mod,move,mut,pub,ref,return,self,
    Self,static,struct,super,trait,true,type,unsafe,use,where,while},
  morekeywords=[2]{bool,char,str,u8,u16,u32,u64,u128,usize,i8,i16,i32,i64,
    i128,isize,f32,f64,Vec,Option,Result,Some,None,Ok,Err},
  morecomment=[l]{//},
  morecomment=[s]{/*}{*/},
  morestring=[b]"
}
\lstdefinestyle{ruklee-rust}{
  language=Rust,
  keywordstyle=\color{rukleeKeyword}\bfseries,
  keywordstyle=[2]\color{rukleeFunction},
  commentstyle=\color{gray}\itshape,
  stringstyle=\color{rukleeString}
}

\definecolor{rukleeInput}{RGB}{231,241,250}
\definecolor{rukleeInputBorder}{RGB}{54,105,150}
\definecolor{rukleeLLM}{RGB}{241,234,250}
\definecolor{rukleeLLMBorder}{RGB}{111,66,193}
\definecolor{rukleeAnalysis}{RGB}{226,245,241}
\definecolor{rukleeAnalysisBorder}{RGB}{20,121,107}
\definecolor{rukleeValidation}{RGB}{255,241,218}
\definecolor{rukleeValidationBorder}{RGB}{190,105,24}
\definecolor{rukleeOutput}{RGB}{230,246,230}
\definecolor{rukleeOutputBorder}{RGB}{50,128,70}
\lstdefinelanguage{RuKLEEDSL}{
  sensitive=true,
  morekeywords={get_arg,get_result,get_field,get_allocation,memory_range,
    memory_between,offset_does_not_wrap,mul_fits,get_type_at_func,
    is_power_of_two,is_valid_for,is_initialized_for_type,c_str_in_allocation,
    has_nul_terminator,is_valid_for_c_str,is_convertible_to_ref},
  morestring=[b]"
}
\lstdefinelanguage{RuKLEEEBNF}{
  sensitive=true,
  morekeywords=[1]{in,and,or,not},
  keywordstyle=[1]\color{rukleeKeyword}\bfseries,
  alsoletter={-},
  morekeywords=[2]{spec,contract,rule,formula,predicate,value,type,logic-op,cmp-op,exp,arg-ref,field,
    arith-op,utility,v-utility,p-utility,p-func,v-func,arguments,utility-func,quantifier,temporal,literal,boolean,
    },
  keywordstyle=[2]\color{rukleeAnalysisBorder}\bfseries,
  morekeywords=[3]{COLLECTION,INTEGER,STRING,IDENTIFIER,\$INTEGER,\$mem,
    forall,exists,always,eventually,previously,next\_state,True,False,
    bool,number,string,Value,Pointer,Allocation,MemoryRange,Layout,Allocator,
    TypeInfo,CallContext,
    get_arg,get_result,get_field,get_allocation,memory_range,memory_between,
    offset_does_not_wrap,mul_fits,get_type_at_func,is_power_of_two,
    is_valid_for,c_str_in_allocation,has_nul_terminator,is_convertible_to_ref},
  keywordstyle=[3]\color{rukleeFunction}\bfseries,
  morecomment=[l]{//},
  commentstyle=\color{gray}\itshape
}
\lstdefinestyle{ruklee-validation}{
  style=ruklee-rust,
  basicstyle=\ttfamily\footnotesize,
  frame=none,
  backgroundcolor=\color{gray!5},
  xleftmargin=.20in,
  framexleftmargin=.16in,
  numbersep=7pt,
  captionpos=b,
  aboveskip=8pt,
  belowskip=8pt
}
\lstdefinestyle{ruklee-dsl}{
  language=RuKLEEDSL,
  backgroundcolor=\color{rukleeCodeBg},
  keywordstyle=\color{rukleeFunction}\bfseries,
  stringstyle=\color{rukleeString},
  rulecolor=\color{gray!55},
  basicstyle=\ttfamily\small
}
\lstdefinestyle{ruklee-record}{
  backgroundcolor=\color{rukleeCodeBg},
  keywordstyle=\color{rukleeKeyword}\bfseries,
  morekeywords={caller_parent,caller,callee,callsite,id,Stack,new,data_mut,dup,set_len},
  rulecolor=\color{gray!55},
  basicstyle=\ttfamily\small
}

\lstdefinestyle{ruklee-example}{
  style=ruklee-rust,
  basicstyle=\ttfamily\footnotesize,
  backgroundcolor=\color{gray!5},
  xleftmargin=.20in,
  framexleftmargin=.16in,
  xrightmargin=.5em,
  framexrightmargin=0pt,
  escapeinside={(*@}{@*)}
}
\tcbset{ruklee-constraint/.style={
  colframe=black,boxrule=0.5pt,colback=white,arc=1mm,
  left=2mm,right=2mm,top=1mm,bottom=1mm}}

\definecolor{rukleePromptBg}{HTML}{F8F9FF}
\definecolor{rukleePromptBorder}{HTML}{DDE3FF}
\definecolor{rukleePromptParamText}{HTML}{1E3A8A}
\definecolor{rukleePromptParamBg}{HTML}{DBEAFE}
\newcommand{\rukleePromptParam}[1]{%
  \textcolor{rukleePromptParamText}{\colorbox{rukleePromptParamBg}{\{\{#1\}\}}}}
\lstdefinelanguage{RuKLEEPrompt}{
  breaklines=true,
  breakindent=0em,
  moredelim=[is][\rukleePromptParam]{\{\{}{\}\}}
}
\lstdefinestyle{ruklee-prompt}{
  language=RuKLEEPrompt,
  basicstyle=\ttfamily\footnotesize,
  backgroundcolor=\color{rukleePromptBg},
  numbers=none,
  frame=none,
  columns=fullflexible,
  keepspaces=true,
  showstringspaces=false
}

\title{Safe Calls, Broken Contracts: Detecting Unsound Encapsulation of Unsafe Calls in Rust Libraries}

\author{
{\rm Shihao Xia$^{1}$ \quad
Xinyan Zhao$^{2}$ \quad
Boqin Qin$^{3}$ \quad
Linhai Song$^{2}$}\\[4pt]
{\em $^{1}$Pennsylvania State University}\\
{\em $^{2}$SKLP, Institute of Computing Technology,
Chinese Academy of Sciences}\\
{\em $^{3}$China Telecom Cloud Technology Co., Ltd.}
}

\date{}

\begin{document}
\maketitle

\begin{abstract}
Rust developers routinely use library crates to build applications, whose
memory safety thus depends on how those crates implement their safe
APIs. When a safe API calls an unsafe function, the crate must uphold
the callee's safety contracts for every use of its APIs permitted by
safe Rust. Unsound encapsulation can expose Rust
applications to memory errors even when the applications are written
entirely in safe Rust.

This paper presents \Tool{}, a fully automated tool for detecting unsound
encapsulation of unsafe calls in Rust crates. 
\Tool{} uses a large language
model (LLM) to extract safety contracts from unsafe functions' documentation
comments and translate them into a domain-specific language (DSL).
\Tool{} maps the entities in each DSL specification to program values at
each call site and generates a symbolic constraint capturing contract
violations. \Tool{} then uses field-dependence-guided compositional symbolic
execution to find a sequence of safe client operations that reaches the call
in a state satisfying the constraint.
We evaluate \Tool{} on 30 Rust crates. It detects 179 violations of
safety contracts for unsafe standard library functions and reports no
false positives, demonstrating its effectiveness.
To date, crate maintainers have fixed
57 of the detected violations and confirmed another 57. RustSec has accepted 33 violations
under nine advisories.


\end{abstract}

\section{Introduction}
\label{sec:intro}

Rust is a systems programming language that combines the low-level control and performance of C and C++ with 
memory safety guarantees of managed languages (\eg, Java, Python)~\cite{rustbook,rustwiki}.
Central to Rust’s design are compile-time checks that enforce ownership and lifetime rules to 
prevent memory errors.
Industrial experience shows that Rust can substantially reduce vulnerabilities~\cite{vanderstoep2022androidrust}.
Major technology companies are adopting
Rust to develop or reimplement security-sensitive software~\cite{vanderstoep2022androidrust,langowski2023windowsrust,
agache2020firecracker}.

Although Rust's compiler ensures memory safety in safe code~\cite{qin2020understanding},
it cannot verify every operation needed in systems programming
(\eg, dereferencing a raw pointer). Rust supports these operations through
\texttt{unsafe} and assigns responsibility for their safety to programmers.
Programmers can declare a function unsafe or place an unsafe block inside
a safe function. The former requires \emph{callers} to satisfy the unsafe
function's safety requirements or \emph{safety contracts}. 
The latter requires the \emph{implementer} of the enclosing safe function
to uphold the safety contracts of all unsafe operations in the block.
The enclosing function can then be used as if it were written entirely in
safe Rust~\cite{rustonomicon,undefinedbehavior}.

\begin{figure}[t]
  \lstset{
    style=ruklee-example,
    basicstyle=\ttfamily\scriptsize,
    framexrightmargin=-0.05in,
    keepspaces=true,
    aboveskip=0pt,
    belowskip=0pt
  }
\begin{lstlisting}
mod interpreter {
  pub const STACK_LIMIT: usize = 1024;
  pub struct Stack { data: Vec<U256>, }
  impl Stack {
    pub fn new() -> Self {
      Self { data: Vec::with_capacity(STACK_LIMIT) }
    }
    pub fn data_mut(&mut self) -> &mut Vec<U256> {
      &mut self.data
    }
    pub fn dup(&mut self, n:usize) -> Result<(), InsErr>{
      let len = self.data.len();
      if len < n { Err(InsErr::Underflow) } 
      else if len + 1 > STACK_LIMIT {Err(InsErr::Overflow)} 
      else {
        unsafe {
          let ptr = self.data.as_mut_ptr().add(len);
          ptr::copy_nonoverlapping(ptr.sub(n), ptr, 1);
          self.data.set_len(len + 1);
        }
        Ok(())
      }
    }
  }}
\end{lstlisting}
\begin{lstlisting}[firstnumber=25]
use crate::interpreter::Stack;
fn PoC() {
  let mut stack = Stack::new();
  let mut data = Vec::with_capacity(1);
  data.push(U256::from(1u64));
  *stack.data_mut() = data;
  let _ = stack.dup(1);
}
\end{lstlisting}
  \mycaption{fig:dup-example}{A safety-contract violation in \texttt{Stack::dup()}
    (top) and a safe client that triggers it (bottom).}{}
   \vspace{-0.2in}
\end{figure}

Rust applications are commonly built upon reusable library crates~\cite{rustcrate},
so the division of safety responsibility extends across crate boundaries.
Clients may assume calling a crate's safe APIs in safe Rust
preserves memory safety. When a safe API calls an unsafe function, the
encapsulation is \emph{sound} only if the crate upholds the unsafe function's
safety contracts for every use permitted by safe Rust~\cite{jung2018rustbelt,undefinedbehavior}.
Unsound encapsulations can introduce memory bugs
even into applications written entirely in safe Rust.
Since the
Rust ecosystem encourages open sharing and reuse of crates~\cite{sharecrate,sharecrate-2}, an unsound encapsulation in
one crate can affect many applications.

Figure~\ref{fig:dup-example} illustrates an unsound encapsulation of an
unsafe call. \texttt{Stack}'s constructor reserves space for 1,024
elements in its vector on line~6. Before duplicating an element,
\texttt{dup()} checks that adding it would keep the stack within this
limit on line~14. It then calls the unsafe function
\texttt{ptr::copy\_nonoverlapping(ptr.sub(n), ptr, 1)} on line~18.
To prevent an out-of-bounds write, the function's safety contract requires
the destination (the second argument) to be writable for the number of
elements specified by the third argument, which is one in this call.
However, the safe method \texttt{data\_mut()} on lines~8--10 lets clients
replace the vector with one of smaller capacity. The check on line~14
can then pass even when the vector is full. The \texttt{PoC()} function
on lines~26--32 shows how a client using only safe Rust can violate the
contract and trigger an out-of-bounds write.

This example shows why crate developers struggle to encapsulate unsafe
calls soundly. First, safety checks often rely on assumptions about program
state (\eg, that \texttt{self.data} has a fixed capacity of 1{,}024 on
line~14 of Figure~\ref{fig:dup-example}), but earlier safe calls can
invalidate these assumptions or let clients do so (\eg, by replacing the
vector on line~30). With no fixed client, developers must consider every
sequence of safe operations the crate's APIs permit.
Second, unsafe functions are numerous and their contracts vary
(\eg, lines~17--19 contain four unsafe calls with distinct requirements).
Even when these contracts are documented explicitly as Rust recommends, interpreting
and enforcing them still requires substantial manual effort. In practice,
violations of unsafe functions' safety contracts are widespread behind
safe crate APIs~\cite{li2025issta,chen2026culpa}.

Existing approaches to detecting unsound encapsulation fall into two broad
groups. 
Program analysis techniques use custom analyses to identify
known bug patterns, verify code against expert-written specifications, or
detect runtime failures~\cite{bae2021rudra, astrauskas2022prusti}. Their coverage of safety contracts is
limited, and encoding additional contracts for unsafe functions as analysis
code, specifications, or runtime checks is laborious.
LLM-based techniques request a large language model 
(LLM) to check Rust code against natural-language contracts with extra information (\eg, bug examples) for better LLM performance~\cite{li2025issta,SafeDep}. 
However, the LLM's code analysis is opaque and difficult to control.
It may overlook existing safety checks, causing false positives, or
miss relevant sequences of safe calls, leaving contract violations undetected.
Overall, no existing techniques can effectively 
detect unsound encapsulation of unsafe calls in Rust crates.

We build \Tool{}, an automated technique for detecting unsound
encapsulation of unsafe calls in Rust crates. The key idea is to use an
LLM to formalize unsafe functions' natural-language safety contracts and
symbolic execution to check whether a client using only a crate's safe
APIs can trigger an underlying unsafe call that violates the callee's contract.
Such a violation shows the unsafe call is unsoundly encapsulated. For
these cases, we use \emph{safety-contract violation} and \emph{unsound
encapsulation} interchangeably throughout this paper.

Building \Tool{} poses two challenges. First, how can we map entities
and properties described informally in natural-language contracts to their distinct
program-value representations across different unsafe call sites?
Second, among the unbounded sequences
of safe client operations, how can we efficiently find one that leads
to a contract violation?

To address the first challenge, we design a domain-specific language (DSL)
for safety contracts and a program analysis that interprets it. The DSL's
syntax defines how contracts refer to program values, and its types specify
which properties of those values a contract can reference. The LLM extracts
contracts from each unsafe function's documentation comments and uses the DSL 
to formalize each contract once. At each call site, the analysis
binds the references of the resulting DSL expressions to the corresponding program
elements and generates constraints over their symbolic values. The DSL
combines built-in memory-safety types with types derived automatically
from function declarations, allowing the same pipeline to handle previously
unseen unsafe functions.

To address the second challenge, we search backward from the safe crate
function containing the target unsafe call for a sequence of safe operations
that establishes a state violating the callee's contract. Without a client
program, we track how earlier calls affect later ones through receiver and
argument fields. We consider four kinds of field updates: instance construction,
methods mutating fields, writes to public fields or public prefixes of
field paths, and writes through returned mutable references.
For each field relevant to a potential violation, 
we trace the field’s dependencies backward. 
For each dependence edge we traverse,
we prepend one operation to the sequence. 
We stop when an update sets the field to the required value or 
gives the client full control over it.
We track all fields on which one depends and branch
when several sites can update the same field. 
Field dependencies can also span instances of different types.
At each update site, we perform forward symbolic execution to check whether the enclosing
function can precede the current sequence. This requires a path through the
update that is jointly feasible with the sequence and leaves the tracked
instance in a state satisfying the sequence's entry constraints.
We call this backward search
\emph{field-dependence-guided compositional symbolic execution}.

We evaluate \Tool{} on 30 randomly sampled public Rust crates, checking
whether their safe APIs soundly encapsulate calls to unsafe functions in
\texttt{library/core}, \texttt{library/std}, and \texttt{library/alloc}.
\Tool{} finds 179 safety-contract violations (including the one in Figure~\ref{fig:dup-example}) 
with no false positives.
We report all violations except those already known to maintainers or
found in closed repositories. Maintainers have fixed 57 and confirmed
another 57. RustSec has accepted 33 under nine advisories.
We compare \Tool{} with six static analyzers
(LockBud~\cite{lockbud}, Prusti~\cite{astrauskas2022prusti},
Rudra~\cite{bae2021rudra}, MIRAI~\cite{mirai}, MirChecker~\cite{mirchecker},
and CULPA~\cite{chen2026culpa}), the LLM-based tool Safe4U~\cite{li2025issta},
and a commercial LLM~\cite{claude-sonnet} with access to local Linux tools but no web search.
The best baseline finds 121 bugs, far fewer than \Tool{}, 
and every baseline that finds bugs also
reports false positives. These results show that \Tool{} effectively
detects safety-contract violations and complements existing Rust bug detectors.
Overall, we make the following contributions.

\begin{itemize}
\item We design a DSL for the safety contracts of unsafe Rust functions
and a program analysis that translates contracts in the DSL into symbolic
constraints for contract violation detection. 

\item We develop field-dependence-guided compositional symbolic execution
to efficiently expose
unsound encapsulation of unsafe calls in Rust crates.

\item We combine these techniques in \Tool{} and evaluate its effectiveness
through extensive experiments.

\end{itemize}

\begin{figure}[!t]
\begin{lstlisting}[
style=ruklee-example,
basicstyle=\ttfamily\scriptsize,
framexrightmargin=-0.05in,
keepspaces=true,
escapeinside={(*@}{@*)}
]
mod example {
  pub struct Test { v1: i32, pub v2: i32, }
  impl Test {
    pub fn new(v1: i32) -> Self {
      Self {v1: v1, v2: 100}
    }
    pub fn consume(self) {}
    pub fn update(&mut self) {
      self.v1 += 1;     
    }
    pub fn get_mut(&mut self) -> &mut i32 {
      return &mut self.v1    
    }  
  }
} 
\end{lstlisting}
\vspace{-10pt}
\begin{lstlisting}[
firstnumber=16,
style=ruklee-example,
basicstyle=\ttfamily\scriptsize,
framexrightmargin=-0.05in,
keepspaces=true,
escapeinside={(*@}{@*)}
]
use example::Test;
fn main() {
  let mut c = Test::new(1);                (*@\hspace*{1.79em}\circnum{1}@*)
  c.update();    // c.v1 = 2, c.v2 = 100   (*@\circnum{2}@*)
  let r = c.get_mut();
  *r = *r + 1;   // c.v1 = 3, c.v2 = 100   (*@\circnum{3}@*)
  c.v2 = 103;    // c.v1 = 3, c.v2 = 103   (*@\circnum{4}@*)
  c.consume();
}
\end{lstlisting}
\vspace{-0.1in}
\mycaption{fig:example}{Updating the fields of a struct instance. }
{\textit{(Circled numbers mark the four ways safe client code can update these fields.)}}
\vspace{-0.2in}
\end{figure}

\section{Background}
\label{sec:back}

This section provides background for this project, including 
Rust’s safety mechanism, unsafe code in Rust, the obligations of using it safely, and its unsound encapsulation in Rust crates.

\subsection{Rust's Safety Mechanism}
\label{sec:safe}

Rust is designed to ensure memory and thread safety through compile-time checks~\cite{rustwiki,rustbook,safe-concurrency-1,safe-concurrency-2,safe-concurrency-3,safe-memory-1}. 
Its safety mechanism centers on two key concepts: \emph{ownership} and \emph{lifetime}. Each value in Rust has exactly one owner variable and is dropped when its owner leaves 
lifetime scope. 
Rust extends this basic rule with moves that transfer ownership and borrowing that provides temporary access through references. 
To preserve safety, the previous owner loses access after a move, while borrowing permits either multiple 
immutable references (\texttt{\&}) or one mutable reference (\texttt{\& mut}) to a value at any time. 
Rust essentially separates mutability from aliasing, thereby helping prevent critical memory and thread safety issues, such as double frees and data races.

In practice, Rust programs often organize data into structs and use struct methods to operate on that data. 
A method's receiver determines how it accesses the instance and its fields, reflecting Rust's safety rules.
For example, 
\texttt{self} on line~7 of Figure~\ref{fig:example} moves 
the instance to \texttt{consume()}, 
which drops the instance on return.
Thus, \texttt{main()} can no longer use \texttt{c} after the call to \texttt{c.consume()} on line 23.
In contrast, \texttt{\&self} borrows the instance immutably, 
allowing the method to read its fields, while \texttt{\&mut self} (\eg, line 8) 
borrows it mutably, allowing the method to modify its fields. 
In both cases, the caller retains ownership of the instance after the method returns.
A method can also return a reference that lets its caller borrow the instance or one of its fields.
For example, \texttt{c.get\_mut()} on line 20 returns a mutable reference to \texttt{c.v1}, 
which is used to update the field on line 21.
Besides using methods, 
clients can update visible struct fields directly.
By default, struct fields are invisible outside their defining module and its descendants but can be made visible using \texttt{pub}. 
However, public visibility does not bypass Rust's safety rules:
modifying a field still requires mutable access to the instance
or the field. For example, if \texttt{c} is immutable, \texttt{main()} cannot modify \texttt{c.v2} on line 22, 
even though \texttt{v2} is public.

\begin{figure}[!t]
\begin{lstlisting}[
style=ruklee-example,
basicstyle=\ttfamily\scriptsize,
framexrightmargin=-0.05in,
keepspaces=true,
moredelim={[is][\contractmark]{(*!}{!*)}}
]
/// # Safety
///
/// Behavior is undefined if any of the following conditions are violated:
/// * `src` must be [valid] for reads of `count * size_of::<T>()` bytes or that number must be 0.
(*!/// * `dst` must be [valid] for writes of `count * size_of::<T>()` bytes or that number must be 0.!*)
/// * Both `src` and `dst` must be properly aligned.
/// * The region of memory beginning at `src` with a size of `count * size_of::<T>()` bytes must *not* overlap with the region of memory beginning at `dst` with the same size.
/// ...
pub const unsafe fn copy_nonoverlapping<T>(src: *const T, dst: *mut T, count: usize) {...}
\end{lstlisting}
\vspace{-0.1in}
\mycaption{fig:std}{An unsafe standard-library function and its safety contracts. }
{\textit{(The contract colored in yellow is violated in Figure~\ref{fig:dup-example}.)}}
\vspace{-0.2in}
\end{figure}

\subsection{Unsafe Rust and Its Safety Contracts}
\label{sec:unsafe}

The Rust compiler checks the safety rules conservatively
and cannot 
verify every safe use of 
low-level operations~\cite{unsaferust,unsafekeyword}. 
To give programmers more flexibility,
Rust supports the \texttt{unsafe} keyword, which lets programmers perform operations whose safety they must ensure themselves.
These operations include dereferencing and manipulating raw pointers, 
accessing mutable static variables, calling unsafe functions, implementing unsafe traits, and reading union fields.
Programmers can declare a function as \texttt{unsafe} (an \emph{unsafe function}) or 
use an \texttt{unsafe} block inside a safe function (an \emph{interior unsafe function}).
These two forms place different safety obligations on the function's implementers and callers.

The safety of unsafe functions depends 
on information available only to their callers.
The callers must therefore ensure the functions' safety requirements, called \emph{safety contracts}, hold at each call site.
Since different teams may write unsafe functions and caller functions separately,
Rust recommends unsafe functions' implementers
document the safety contracts explicitly in the \texttt{Safety} section of the functions'
documentation comments~\cite{documentationcomments,unsafekeyword,ruststdguide}.
Figure~\ref{fig:std} illustrates this convention for \texttt{ptr::copy\_nonoverlapping<T>(src: *const T, dst: *mut T, count: usize)}. 
Lines 4--7 list four safety contracts that callers must satisfy at each call site.

In contrast, the implementers of interior unsafe functions must guarantee 
the internal 
unsafe operations are safe for every use permitted by the functions' interfaces and 
no safe caller function can trigger undefined behavior. 
Callers can then use interior unsafe functions like safe functions without worrying about the internal unsafe operations~\cite{rustonomicon,undefinedbehavior}. 
A prior study finds that calls to unsafe functions account for most unsafe 
operations in unsafe blocks~\cite{unsafestats}. 
Preserving Rust’s safety guarantees therefore largely depends on interior unsafe functions upholding the safety contracts of the unsafe functions they call.

\subsection{Unsound Encapsulation in Rust Crates}
\label{sec:crate}

Rust developers commonly use third-party library crates to build applications. 
They declare their dependencies in \texttt{Cargo.toml}, and Cargo, Rust’s package manager, fetches those dependencies from crates.io~\cite{rustcrate}.
At the time of writing, crates.io hosts more than 300,000 crates and has recorded over 500 billion downloads~\cite{crateio}. 
These crates provide reusable components that make it easier to build a wide range of Rust software~\cite{vanderstoep2022androidrust,langowski2023windowsrust,agache2020firecracker}. 

Programmers expect calls to safe APIs of third-party crates to be free of undefined behavior. 
When a safe API calls an unsafe function internally, 
the crate must ensure that the unsafe function’s safety contracts hold for every state reachable 
through safe client code. 
This is difficult when several methods operate on the same struct instance.
One safe method may change the instance's state in a way that 
invalidates an assumption behind another method’s safety check, leading to \emph{unsound encapsulation} of the unsafe function.
Figure~\ref{fig:dup-example} illustrates this problem. The check on line~14 uses a fixed stack limit of 1,024 and assumes that \texttt{self.data} has capacity for that many elements.  
As \texttt{PoC()} shows on line 30, an earlier safe operation can replace \texttt{self.data} with a smaller-capacity vector.
The check can then pass even when 
the vector is full.

\section{Overview of \Tool{}}
\label{sec:overview}

\begin{figure}[tp]
\centering
\includegraphics[width=\columnwidth]{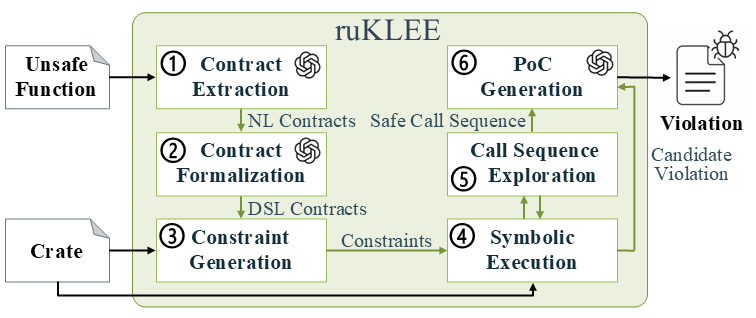}
\mycaption{fig:overview}
{The workflow of \Tool{}.}
{}
\end{figure}

\Tool{} detects unsafe calls whose safety contracts can be violated through
a Rust crate's safe APIs. It takes as input the source code of the crate
and the unsafe functions it calls, whose documentation comments describe
their safety contracts as Rust recommends. For each violation, \Tool{}
reports the details (\eg, location, violated contract) 
and a validated proof-of-concept (PoC) program.

Figure~\ref{fig:overview} shows \Tool{}'s six components.
\textcircled{1}~For each unsafe function, an LLM extracts safety contracts
from its documentation comments.
\textcircled{2}~The LLM translates these contracts into DSL specifications
that can be reused across crates.
\textcircled{3}~At each unsafe call site, \Tool{} identifies the safe crate
APIs that reach it and generates a call-site-specific constraint for each contract.
The constraint specifies when the call violates the contract.
\textcircled{4}~\Tool{} symbolically executes each such API in isolation,
treating primitive parameters as client-controlled. If these parameters
suffice to trigger a violation, \Tool{} proceeds to PoC generation.
\textcircled{5}~If the violation depends on fields of a receiver or
an argument, \Tool{} searches for a sequence of safe calls that sets
those fields to the required values or gives the client full control
over them. At each step, \Tool{} uses symbolic execution to
check whether a call to the candidate function can precede the current
sequence.
\textcircled{6}~\Tool{} uses the resulting sequence to generate a PoC. It symbolically executes the entire PoC to confirm
the violation constraint holds immediately before the unsafe call.

\Tool{} supports two complementary uses. \Tool{} helps crate developers
check their safe APIs before release and crate users identify unsound
APIs that require extra care.

\section{Translating Natural Language Safety Contracts into Formal Constraints}
\label{sec:constraints}

We co-design a domain-specific language (DSL) and a program analysis
to separate per-function contract formalization from per-call-site
constraint generation.
An LLM extracts natural-language
safety contracts from each unsafe function's documentation comments
and formalizes them in the DSL. 
These specifications are independent of any call site and can be reused
across crates.
At each call site, the analysis maps the
references in each DSL expression 
to the corresponding program elements and generates a constraint that
captures when the call violates the contract.
Compared with direct constraint generation by the LLM, this design more accurately maps entities described in natural language to
call-site values, 
by keeping call-site context out of the LLM's input
and using the DSL grammar to restrict its output. 

This section describes
the three components of this process: contract extraction, DSL
formalization, and constraint generation.


\subsection{Safety-Contract Extraction}
\label{sec:extract}

We extract safety contracts from the documentation comments of public unsafe functions. 
We first parse each input file into an abstract syntax tree (AST) and 
identify the nodes for public unsafe functions. For each of these nodes, 
we collect the documentation comments from its descendants. 
We then send a separate prompt for each function to an LLM, asking it to extract the function’s safety contracts from the comments.

The prompt first describes the extraction task and provides the function declaration, 
its line number in the source file, 
and the function’s documentation comments. It then gives the LLM six instructions for identifying individual safety contracts. 
For example, the LLM should split compound requirements into contracts that can be checked separately and treat examples only as illustrations. 
Finally, the prompt asks the LLM to return a JSON array with one object per contract. Each object includes the contract in natural language and information about the function it applies to.

Figure~\ref{fig:std} shows the documentation comments of \texttt{ptr::copy\_nonoverlapping<T>(src: *const T, dst: *mut T, count: usize)}. 
\Tool{} extracts one natural-language safety contract from each of 
lines 4--7. 
The first two contracts require that \texttt{src} be valid for reading \texttt{count}
elements of type \texttt{T} and that \texttt{dst} be valid for writing
the same number of elements. The third requires both pointers to be properly
aligned. The fourth requires the source and destination
ranges to be disjoint.

\subsection{Contract Formalization}
\label{sec:rule-translation}

\begin{figure}[tbp]
\centering
\begin{lstlisting}[
   language=RuKLEEEBNF,
  numbers=left,
  numberstyle=\tiny\color{gray},
  numbersep=2pt,
  frame=single,
  framesep=3pt,
  framerule=0.4pt,
  framexleftmargin=8pt,
  framexrightmargin=0pt,
  xleftmargin=11.4pt,
  xrightmargin=3.4pt,
  rulecolor=\color{gray!45},
  backgroundcolor=\color{gray!5},
  basicstyle=\ttfamily\scriptsize,
  keepspaces=true,
  columns=fixed
]
<contract> ::= <exp>
<exp>      ::= <predicate> | "not" <exp> |"("<exp>")"
            | <exp> <logic-op> <exp>
<predicate>::= <value> <cmp-op> <value> | <value>
<value>    ::= <literal> | <arg-ref> | "("<value>")"
            | <value> <arith-op> <value> 
            | <value>.<field>
<logic-op> ::= "and" | "or"
<cmp-op>   ::= "==" | "!=" | "<" | "<=" | ">" | ">="
<literal>  ::= INTEGER | STRING | "True" | "False"
<arith-op> ::= "+" | "-" | "*" | "/" | "%"
<arg-ref>  ::= $INTEGER
<field>    ::= IDENTIFIER | "$mem"
\end{lstlisting}
\vspace{-0.1in}
\mycaption{fig:ruklee-grammar}
{The DSL syntax.}
{\textit{(Angle brackets enclose nonterminals 
and double quotes enclose literal terminals.)}}
\vspace{-0.2in}
\end{figure}

\Tool{} uses an LLM to formalize each natural-language safety contract
in the DSL, whose grammar we define in extended Backus--Naur form (EBNF).
In the next stage, \Tool{} translates each formalized contract into a
constraint using the program analysis co-designed with the DSL.

\boldparagraph{Domain-Specific Language.}
The DSL has a fixed syntax and an extensible set of types. Its syntax
defines how to reference program values and their properties, build
expressions and predicates, and combine them into specifications.
Each type defines which properties are available.


Since each extracted safety contract specifies what must hold 
when its associated unsafe function is called, we treat the call as implicit throughout
the following discussion.

\underline{\emph{DSL syntax.}}
As shown in Figure~\ref{fig:ruklee-grammar},
a formalized contract is a Boolean expression built from predicates and logical operators.
A predicate compares two values or directly evaluates a Boolean value.
The operators \texttt{and}, \texttt{or}, and \texttt{not}
combine or negate expressions to form compound requirements.
A value can be a literal, an argument of the unsafe call,
the result of an arithmetic operation,
or a field of a compound value.
We use \texttt{\$i} to refer to the argument at index \texttt{i}.
We use one-based indexing, with arguments first, followed by the generic type parameter, if present, and finally the return value.
Each pointer or reference value has a \texttt{\$mem} field
of type \texttt{MemoryView}.

\underline{\emph{DSL types.}}
We define DSL types to specify the properties of program entities that 
the LLM can use when formalizing safety contracts. 

For memory-safety requirements, we define two types:
\texttt{MemoryView} and \texttt{MemoryObject}.
Each pointer or reference in a formalized contract has an associated
\texttt{MemoryView}, which describes the memory it points to according
to its pointee type.
A \texttt{MemoryObject} represents a memory allocation and is
based on KLEE's memory-object abstraction~\cite{cadar2008klee}.

A \texttt{MemoryView} has 10 fields.
\texttt{start}, \texttt{end}, \texttt{size}, and \texttt{alignment}
describe its location and layout.
\texttt{readable\_size} and \texttt{writable\_size} give the numbers
of contiguous readable and writable bytes available from \texttt{start}
to the end of the containing memory allocation.
\texttt{readable} and \texttt{writable} indicate whether the entire view
fits within these respective ranges.
\texttt{valid} indicates whether the view contains an initialized value
that satisfies the pointee type's validity requirements.
Finally, \texttt{allocation} refers to the associated \texttt{MemoryObject}.

\texttt{MemoryObject} has nine fields. 
Five describe basic properties: \texttt{address}, 
\texttt{size}, \texttt{end}, \texttt{alignment}, and \texttt{id}. 
The \texttt{live} field indicates whether 
the allocation has not yet been deallocated.  
\texttt{allocator\_id} identifies the allocator responsible for the allocation. 
The remaining two fields record the size and alignment requested in the memory allocation call. 

We also build an AST-based tool that extracts the types 
used in unsafe API signatures and adds them to the DSL. 
This automatically extends the DSL’s type 
definitions as we add support for new unsafe APIs.

\boldparagraph{Prompting the LLM.}
We use an LLM to translate each natural-language safety contract into the DSL.
The prompt describes the task and provides the unsafe function's declaration,
the DSL definition, and the extracted contract.
It also specifies requirements, such as using only the provided grammar
and explicitly stating when the DSL cannot express the contract.
Finally, it asks the LLM to output the formalized contract as plain DSL text.
The DSL expression of the contract violated
in Figure~\ref{fig:dup-example} is \texttt{\$3 * \$2.\$mem.size <= \$2.\$mem.writable\_size}, 
specifying that the third argument multiplied by the size
of the second argument's pointee type must not exceed the number of writable
bytes available from the second argument.

\subsection{Constraint Generation}
\label{sec:constraints}

We co-design a program analysis with the DSL. At each unsafe call site,
the analysis translates each formalized contract into a symbolic expression
for its violation, by mapping DSL elements to
internal representations in our symbolic execution engine, which is
built upon KLEE~\cite{cadar2008klee}.

First, we resolve argument references using their indices.
We replace argument references with their symbolic expressions
at the call site and resolve generic 
type parameters to their instantiated types.

Second, we translate field accesses on program-defined types.
Using KLEE’s representations of program objects,
we resolve each access to the corresponding symbolic field value
or memory read.

Third, we translate fields of \texttt{MemoryView} and \texttt{MemoryObject}.
For a memory view, \texttt{start} is the pointer or reference's symbolic value,
\texttt{size} and \texttt{alignment} come from the pointee type,
and \texttt{end} is \texttt{start + size}.
We resolve the allocation through address-range checks using
KLEE's \texttt{AddressSpace::resolveOne()} API.
\texttt{readable\_size} and \texttt{writable\_size} measure the remaining
readable and writable bytes from \texttt{start} in that allocation;
\texttt{readable} and \texttt{writable} check whether the view's size
fits within these respective extents.
We add a byte-level map to track whether a write occurs on each byte,
and treat a byte as readable after at least one write. 
\texttt{valid} is only for \texttt{str} 
and it requires valid UTF-8 encoding.
We obtain most \texttt{MemoryObject} fields from KLEE's allocation records.
We additionally record the originally requested size and alignment
and track allocation liveness, 
setting \texttt{live} to false upon deallocation.

Fourth, we translate the remaining literals and logical, 
comparison, and arithmetic operators into KLEE’s representations, 
then negate the resulting expression.

For example, on line~18 of Figure~\ref{fig:dup-example}, the third
argument specifies one element, and the second is a pointer
to a 32-byte element. Let $\mathtt{ptr}$ denote the symbolic variable of
the second argument and $\mathtt{alloc}$ its underlying allocation.
The resulting constraint for the violated contract is
$\neg(32 \leq \mathtt{alloc.address} + \mathtt{alloc.size} - \mathtt{ptr})$.
It holds when fewer than 32 bytes remain between $\mathtt{ptr}$ and the
end of the allocation, so the write would violate the contract.

\section{Field-Dependence-Guided Compositional Symbolic Execution}
\label{sec:se}

For each violation constraint, we use field-dependence-guided compositional
symbolic execution to search for a sequence of safe client operations 
that triggers the violation at the unsafe call site.
Our analysis is \emph{compositional}: without a given client program,
we symbolically execute individual crate functions and combine their results
to check whether earlier calls can establish the states required
by later calls to trigger the violation.
Our analysis is \emph{field-dependence-guided}: methods often share states
through instance fields, so we build candidate call sequences backward 
by selecting functions that can modify relevant fields.
We iteratively follow field dependences until all required values
are established by method execution or fully controllable
through safe client code.
This section gives details about the analysis.

\subsection{Single-Function Symbolic Execution}
\label{sec:single}

Symbolic execution engines such as KLEE~\cite{cadar2008klee} typically
start at \texttt{main()}, but we analyze public functions and methods
in Rust crates without a client program.
We also explore different call sequences, so analyzing each from scratch
would repeatedly execute the same functions.
We therefore extend KLEE to symbolically execute any public function
or method independently and reuse its results across call sequences,
reducing analysis cost.
We define \emph{single-function symbolic execution} as follows:
\[
  SymbolicExecution(fun, \ell, c=\top) \rightarrow P
\]

Here, $fun$ is the analyzed function, 
$\ell$ is the inspection point, and $c$ is an optional violation
constraint evaluated at $\ell$.
The inspection point is an unsafe call for contract checking
or a field assignment for checking whether it establishes a required
instance state.
The output is a list of feasible paths ending at a function return
or the unsafe call under analysis.
Each path records its accumulated constraints and a memory state
representing memory-object locations and contents as concrete values
or symbolic expressions.

\boldparagraph{Symbolic Execution.}
\Tool{} first allocates and initializes memory objects for function parameters.
It creates symbolic values constrained by their types for primitive parameters
and recursively allocates memory for fields of structs (including the receiver)
and elements of arrays.
For references, it allocates the referenced objects and points the references
to them.
For enums, it uses a symbolic discriminant to select a declared variant
and allocates memory for its fields.
\Tool{} also labels inputs by whether crate clients can control them
through safe Rust.
Primitive parameters are marked as \emph{any}, since callers can choose
any valid value of their type.
Struct fields start as \emph{unknown}, since their possible values depend
on field visibility and the crate's safe APIs.

\Tool{} extends KLEE's symbolic execution to track each
allocation's originally requested size and alignment, liveness,
and allocator ID, as described in Section~\ref{sec:constraints}.

At the target unsafe call, \Tool{} conjoins the constraints collected
by KLEE, the violation constraint $c$, and the input-parameter constraints.
It then queries a solver to check whether this conjunction is satisfiable.
\Tool{} handles three cases:
(1) If the conjunction is unsatisfiable, the violation cannot occur,
so \Tool{} discards the path.
(2) If the conjunction is satisfiable and all relevant inputs are client-controlled (\emph{any}),
\Tool{} reports a candidate violation for validation.
(3) If the conjunction is satisfiable but depends on \emph{unknown} fields,
\Tool{} retains the path and these fields for call-sequence analysis,
since satisfiability alone does not establish that safe client code
can construct the required instance fields.

If $\ell$ is a field assignment, \Tool{} symbolically executes the function
until it returns, discarding infeasible paths and those that do not
execute the assignment.
For each remaining path, it examines the constraints on the field's value
to determine whether it depends only on client-controlled values
or also on unknown fields.

\boldparagraph{Modeling Containers.}
\Tool{} models widely used container types because their
complex memory management
makes direct symbolic execution costly and
error-prone. For each container instance, 
\Tool{} uses symbolic variables to
represent its key properties and tracks the mapping from symbolic keys or indices
to symbolic element values.

\Tool{} models container operations with summaries that can return symbolic
values, update the container's symbolic state, 
or add constraints to \Tool{}’s execution state. 
We group operations by their main effect.
\textcircled{1}~\emph{Construction and conversion.}
\Tool{} creates fresh symbolic variables for the new container and
constrains them using the arguments. When an
operation allocates backing storage, \Tool{} creates a symbolic allocation
and relates its properties to the container variables.
\textcircled{2}~\emph{Property queries and updates.}
\Tool{} computes query results from symbolic properties and adds
constraints to define updated property values.
\textcircled{3}~\emph{Element operations.}
\Tool{} reads or updates the element map and adjusts related properties (\eg, length) 
as needed.

In sum, \Tool{} models 13 container types (\eg, \texttt{Vec}, \texttt{HashMap},
\texttt{Arc}). For example, \Tool{} models each \texttt{Vec} with four symbolic variables
for its buffer pointer (\texttt{ptr}), length (\texttt{len}), capacity
(\texttt{cap}), and element size in bytes (\texttt{elementsize}), plus
the \texttt{elements} map tracking element values by index. 
For example, for line~28 of Figure~\ref{fig:dup-example}, the summary for
\texttt{Vec::with\_capacity(1)} sets \texttt{ptr} to the start of the
allocation, \texttt{len} to zero, and \texttt{cap} to one. The push on
line~29 maps index zero to the \texttt{U256} value in \texttt{elements}.
\texttt{self.data.as\_mut\_ptr()} on line 17 returns the buffer pointer of \texttt{self.data}.

\boldparagraph{Running Example.}
\Tool{} symbolically executes \texttt{dup()} in Figure~\ref{fig:dup-example}
and finds one path to the unsafe call on line~18. The value constraints set local variables
$\mathtt{len}$ to $\mathtt{self.data.len}$ and $\mathtt{ptr}$ to
$\mathtt{self.data.ptr} + 32 * \mathtt{len}$, where each vector element
occupies 32 bytes. In the violation constraint, the allocation starts at
$\mathtt{self.data.ptr}$ and spans $32 * \mathtt{self.data.cap}$ bytes.
Canceling the base address and dividing both sides of the violation
inequality by 32 simplifies the combined constraints to
\[
\begin{aligned}
&(\mathtt{self.data.cap} - \mathtt{self.data.len} < 1) \\
&\quad {}\land (\mathtt{self.data.len} \ge n)
       \land (\mathtt{self.data.len} + 1 \le 1024).
\end{aligned}
\]

\begin{algorithm}[t]
\caption{Backward call sequence exploration}
\label{alg:call-sequence}
\small
\begin{algorithmic}[1]
\Require Public function $\mathit{fun}_0$, unknown fields $F$, and constraints $\Phi_0$
\Ensure Partial call sequences $\Pi$, or $\emptyset$ if none are found
\State $Q_0 \gets [i.f@\mathit{fun}_0 \mid i.f \in F]$
\State $\Pi_0 \gets$ one sequence $[\mathit{fun}_0]$ per entry in $Q_0$
\State Initialize stack $W$ with $(Q_0,\Phi_0,\Pi_0,\mathtt{nil})$
\While{$W \neq \emptyset$}
  \State Pop $S=(Q,\Phi,\Pi,\ell)$ from $W$
  \If{\Call{CanFinish}{$Q, \Phi$}} 
  \State \Return $\Pi$
  \EndIf
  \State Let $i.f@\mathit{fun}$ be the first unmarked term in $Q$
  \If{$\ell=\mathtt{nil}$}
    \ForAll{$\ell' \in \Call{FindUpdateSites}{i.f}$}
      \State Push $(Q,\Phi,\Pi,\ell')$ onto $W$
    \EndFor
  \Else
    \State $g \gets$ \Call{GetFunction}{$\ell$}
    \State $P \gets$ \Call{SymbolicExecution}{$g,\ell,\top$}
    \If{\Call{CanPrepend}{$P,\Pi$}}
    \State $(Q',\Phi',\Pi') \gets$ \Call{UpdateTask}{$S,P,g$}
    \State Push ($Q',\Phi',\Pi',\mathsf{nil}$) onto $W$
    \EndIf
  \EndIf
\EndWhile
\State \Return $\emptyset$
\end{algorithmic}
\end{algorithm}

\subsection{Call Sequence Exploration}
\label{sec:context}

\Tool{} searches backward for a sequence of safe operations that gives
the client enough control over field values to trigger a safety-contract
violation. The next stage validates the resulting sequences by generating
a PoC program.

The search traces field dependencies backward across calls. 
For example, if a
method assigns \texttt{self.f2} to \texttt{self.f1}, a requirement
on \texttt{self.f1} at the method’s return to trigger a violation 
becomes a requirement on
\texttt{self.f2} at the method's entry. 
Dependencies can also cross instances.
If the method assigns \texttt{o.f} to \texttt{self.f1}, the search
continues with operations on \texttt{o}’s type that can update \texttt{o.f}.
When multiple sites can update a field, \Tool{} explores each site
in a separate task.

\boldparagraph{Search Algorithm.}
Algorithm~\ref{alg:call-sequence} maintains a worklist $W$ of tasks
$(Q,\Phi,\Pi,\ell)$. Each entry in $Q$ is a constant or a term
$i.p@\mathit{fun}$ denoting the value of field path $p$ in instance $i$
just before the call to $\mathit{fun}$. A term marked $\mathtt{any}$
is client-controlled. 
$\Phi$ is a formula over values in $Q$. It conjoins the negated safety
contract, the path constraints for reaching the target unsafe call 
in the enclosing function,
and the constraints relating symbolic values. For each entry in $Q$,
$\Pi$ stores the partial call sequence found by searching backward
from the function containing the target unsafe call.
When set, $\ell$ is an update site
for the first unmarked term in $Q$.

Line 1 of Algorithm~\ref{alg:call-sequence} initializes Q with the unknown fields from symbolic execution of $\mathit{fun}_0$, the function containing the target unsafe call.
Each field starts with the sequence $[\mathit{fun}_0]$ on line 2.
For each task, \textsc{CanFinish}() checks whether the marked entries in $Q$
suffice to satisfy $\Phi$ on line 6. If so, \Tool{} returns the current call sequences
for validation. Otherwise, it handles the first unmarked entry in $Q$.
If $\ell$ is unset,
\textsc{FindUpdateSites}() identifies candidate update sites, and \Tool{} adds one task per site to $W$ on lines 11--13. If $\ell$ is set,
\Tool{} symbolically executes the function containing $\ell$ on line 16, 
and checks whether a call to that
function can precede the term's call sequence on line 17.
If so,
\textsc{UpdateTask}() computes the successor task on line 18, and \Tool{} adds it
to $W$ on line~19.

\begin{table}[t]
\centering
\mycaption{tab:trace}
{Search tasks when detecting the violation in Figure~\ref{fig:dup-example}.}
{}
\small
\begin{tabular}{|c|c|c|c|}
\hline
Task & $Q[0]$ & $\Pi[0]$ & $\ell$ \\ \hline \hline
$S_0$ & $\mathtt{self.data.cap}@d$ & $[d]$     & $\mathtt{nil}$        \\ \hline 
$S_1$ & $\mathtt{self.data.cap}@d$ & $[d]$     & $\ell_{\mathtt{new}}$ \\ \hline
$S_2$ & $\mathtt{self.data.cap}@d$ & $[d]$     & $\ell_m$              \\ \hline
$S_3$ & $\mathtt{ret.cap}@m$       & $[m,d]$   & $\mathtt{nil}$        \\ \hline
$S_4$ & $\mathtt{ret.cap}@m$       & $[m,d]$   & $\ell_c$              \\ \hline
$S_5$ & $\mathtt{cap}@c$ ($\mathsf{any}$)       & $[c,m,d]$ & $\mathtt{nil}$        \\ \hline
\end{tabular}
\par\vspace{4pt}
\begin{minipage}{0.9\columnwidth}
\footnotesize
$d=\mathtt{dup()}$, $m=\mathtt{data\_mut()}$, and $c=\mathtt{with\_capacity()}$.
In every task, $\Phi = (Q[0] - Q[1] < 1) \land (Q[1] \ge n@d) \land (Q[1] + 1 \le 1024)$,
$Q[1]=\mathtt{self.data.len}@d$, and $\Pi[1]=[d]$. 
For brevity, we show the new value directly in $Q[0]$ and omit from
$\Phi$ the equality linking the old and new values.
\end{minipage}
\end{table}

\underline{\emph{Finding field updates.}}
\textsc{FindUpdateSites}($i.p$) searches the public interface of $i$'s
type for the four kinds of updates to $i.p$ or its prefixes illustrated
in Figure~\ref{fig:example}. 
It uses the return instruction for constructors
and methods that return a mutable reference to the field or a prefix,
and the assignment itself for methods that write to either.
If every field along a prefix is public, the client can assign to that
prefix directly. \textsc{FindUpdateSites}() creates a special update site
for this write, allowing \textsc{UpdateTask}() to update the task without
looking up or symbolically executing an enclosing function.
The search skips methods that move $i$ because
later calls can no longer use it.

\underline{\emph{Checking feasibility.}}
\textsc{CanPrepend}() pairs each path from symbolically executing the
candidate call with each stored path combination for the sequence.
The candidate and the sequence's first call may share a receiver, or
the candidate may create or modify an instance that the first call
uses as its receiver or an argument. In either case, the check links
the instance's state at the candidate's return to its state at the first call’s entry. 
It succeeds if at least one pair has jointly
satisfiable path and linking constraints.

\underline{\emph{Updating search tasks.}}
For a feasible extension, \textsc{UpdateTask}() removes the selected term's
sequence from $\Pi$ and prepends the candidate call to it. 
It then replaces the term in $Q$ with one
entry for each symbolic value on which the term depends at call entry.
It marks entries for the candidate call's primitive parameters as
$\mathtt{any}$.
If the call
assigns to a prefix of the selected term, it applies the remaining field
path to the assigned value and adds the result to $Q$. 
For each new entry, \textsc{UpdateTask}() stores a copy of the extended
sequence in $\Pi$. It adds to $\Phi$ the constraints that relate the
original term to the new values.
If the call returns a mutable reference, \textsc{UpdateTask}() uses 
$\mathtt{ret}$ to denote the value
the client writes through the reference. 
If the assigned value comes from a
client-controlled trait implementation, \textsc{UpdateTask}() keeps the
selected term and marks it as $\mathtt{any}$.
For a public prefix, \textsc{UpdateTask}() preserves the term's location and call sequence. 
If the entire field path is public, it marks
the term as $\mathtt{any}$. If only a prefix is public, it replaces that
prefix with a fresh symbolic value representing a client-created object.

\underline{\emph{Stopping the search.}}
\textsc{CanFinish}() first searches for an assignment to controlled
entries that makes $\Phi$ hold for every assignment to uncontrolled entries.
Each round has two operations:
(1) \emph{Generation}: a solver finds a candidate controlled assignment
that makes $\Phi$ hold for every uncontrolled counterexample
returned by earlier verification steps.
(2) \emph{Verification}: the solver fixes the controlled entries
to the candidate values found by generation and searches for an uncontrolled assignment
that falsifies $\Phi$.
Any such assignment is retained as a counterexample
for subsequent generation steps.
The check succeeds when verification proves that no counterexample exists.
It ends without success if generation finds no candidate
or a configurable round limit is reached.

If unsuccessful, \textsc{CanFinish}() repeats the procedure
for the weaker condition $R \Rightarrow V$, where $\Phi = R \land V$,
$V$ is the negated safety contract, and $R$ contains the remaining
constraints.
\textsc{CanFinish}() searches for values of controlled entries that 
guarantee $V$ holds
for every assignment to uncontrolled entries that satisfies $R$.

\boldparagraph{Running Example.}
Table~\ref{tab:trace} traces the search for the violation in
Figure~\ref{fig:dup-example}. Initially, $Q[0]$ and $Q[1]$ denote
$\mathtt{self.data.cap@dup()}$ and $\mathtt{self.data.len@dup()}$,
respectively. Symbolic execution of \texttt{dup()} already marked
$\mathtt{n@dup()}$ as $\mathtt{any}$, so the search omits it from $Q$.

The search finds no direct update to $Q[0]$ but finds two update sites
for its prefix \texttt{self.data}. It creates $S_1$ for the return of the
constructor \texttt{new()} and $S_2$ for the return of
\texttt{data\_mut()}, which exposes the prefix through a mutable reference.
Processing $S_2$ yields $S_3$ by prepending \texttt{data\_mut()} to the
call sequence and replacing $Q[0]$ with $\mathtt{ret.cap@data\_mut()}$.
Here, $\mathtt{ret}$ denotes the object the client writes through the
returned reference.
Since $\mathtt{ret}$ has type \texttt{Vec}, \Tool{} searches for safe
public \texttt{Vec} operations that set its capacity. Using the model of \texttt{Vec} containers 
in
Section~\ref{sec:single}, \Tool{} identifies \texttt{with\_capacity()} and creates
$S_4$. The function sets the capacity to its primitive parameter
\texttt{capacity}, so \Tool{} replaces $Q[0]$ with
$\mathtt{capacity@with\_capacity()}$, marks it as $\mathtt{any}$, and
prepends \texttt{with\_capacity()} to the call sequence.

\textsc{CanFinish}() returns false for $S_0$--$S_4$. For $S_5$, the second
check tries progressively smaller values of $\mathtt{capacity}$ and $n$
until they both
reach zero. With these values, the safety contract is violated for
every value of $\mathtt{self.data.len}$ allowed by the path constraints.
\textsc{CanFinish}() therefore returns true, and \Tool{} passes the two
sequences [\texttt{with\_capacity()}, \texttt{data\_mut()}, \texttt{dup()}]
and [\texttt{dup()}] to the PoC generator for validation.

\subsection{Violation Validation}
\label{sec:poc}

For each potential violation, we give the LLM the identified call
sequences, the target unsafe call, its enclosing function, and the safety
contract. We ask it to generate a concrete PoC that triggers the violation
using only safe Rust. We allow up to three attempts, with feedback from
earlier failures on each retry. We report a bug only if the PoC compiles
with the Rust compiler and symbolic execution confirms that it reaches
the unsafe call with the contract violated.

Lines~26-32 of Figure~\ref{fig:dup-example} show a generated PoC. It
creates a \texttt{Stack} and uses the mutable reference returned by
\texttt{data\_mut()} to replace its private \texttt{data} field with a
one-element vector created by \texttt{Vec::with\_capacity(1)}. It then
calls \texttt{dup()}. The unsafe call on line 18 writes one element past the end
of the vector's allocation. \Tool{} therefore reports 
a safety-contract violation at the call.


\section{Evaluation}
\label{sec:ruklee-evaluation}

\boldparagraph{Implementation.}
We implement \Tool{} in Python, Rust, and C++.
Our Python code interacts with two OpenAI models. 
We use GPT-5.6 Sol to extract and translate rules, 
and GPT-5.4 mini to generate PoC programs. 
This choice follows OpenAI’s descriptions of GPT-5.6 Sol as a model for complex professional work and GPT-5.4 mini as a fast, 
efficient model with strong coding capabilities~\cite{openai2026gpt56sol,openai2026gpt54mini}.
We access both models through OpenAI’s APIs 
and set their reasoning effort to medium.
Our Rust code collects source-code information for input Rust programs.
We use the \texttt{syn} crate~\cite{synrepo} to parse Rust source files 
into ASTs and extract documentation comments.
We also implement an MIR pass to collect information about field visibility and parameter 
mutability and encode it in LLVM debug metadata for subsequent symbolic execution on LLVM IR. 
We build our symbolic execution engine in C++ on top of KLEE~\cite{cadar2008klee}.

\boldparagraph{Research Questions.}
We design experiments to address the following three research questions.

\begin{itemize}
  \item \emph{Effectiveness:}
  How well does \Tool{} detect safety-contract violations at unsafe call sites?

  \item \emph{Advancement:}
  How does \Tool{} compare with existing Rust bug detection techniques
  on this task?

  \item \emph{Rationality:}
  How much does each component contribute to \Tool{}'s ability to detect safety-contract violations?
\end{itemize}

\begin{table}[t]
\centering
\mycaption{tab:crates}
{Benchmark crates and their categorization.}
{}
\vspace{-0.05in}
\footnotesize
\setlength{\tabcolsep}{3pt}
\renewcommand{\arraystretch}{0.95}
\renewcommand{\tabularxcolumn}[1]{m{#1}}
\begin{tabularx}{\columnwidth}{
  |>{\raggedright\arraybackslash}m{0.32\columnwidth}
  |>{\raggedright\arraybackslash}X|
}
\hline
\textbf{Category (\# of crates)} & \textbf{Crates} \\ \hline \hline
\textbf{Data structures} (7) &
bitm, fast-able, i\_tree, ptr\_hash, qwt, splay\_tree, stackvector \\ \hline
\textbf{Systems} (8) &
cyberex, falcon\_capstone, file\_mmap, grubbnet, hugepage-rs,
lurk-cli, memmap, talc \\ \hline
\textbf{Crypto/blockchain} (6) &
aegis, halo2curves-axiom, jh, revm, rust-crypto, shaman \\ \hline
\textbf{Data parsing} (4) &
arrow2, fast-float, jomini, parsepatch \\ \hline
\textbf{Graphics} (3) &
azul-css, i\_triangle, meshopt \\ \hline
\textbf{Computing} (2) &
hftbacktest, roqoqo-quest \\ \hline
\end{tabularx}
\vspace{-0.2in}
\end{table}

\boldparagraph{Benchmarks.}
We focus on the safety contracts of unsafe functions defined in three
Rust standard library directories: \texttt{library/std},
\texttt{library/core}, and \texttt{library/alloc}. 
These functions are
widely used by third-party crates~\cite{chen2026culpa}. Many perform
low-level operations, so violating their contracts can lead to serious
memory-safety issues.

We randomly sample 30 crates from crates.io~\cite{crateio}, each with
more than 10,000 downloads. We verify that each crate calls at least one
unsafe function defined in one of the three directories. 
Table~\ref{tab:crates} groups the crates into six categories. 
Seven provide data structures, 
eight are systems libraries or tools, 
six support cryptography or blockchain applications, 
four parse data, 
three support graphics, 
and two provide scientific or financial computing.
We find public repositories for all crates, 
with 28 on GitHub and two on Gitee. 
Of the GitHub repositories, 15 have more than 100 stars, including seven with more than 1,000. Across all 30 crates, the source-code size ranges from 67 to 93,040 lines.

\boldparagraph{Evaluation Metrics.}
We manually review all reports generated by \Tool{} and classify each as a true positive or a false positive. 
For each report, we  examine the original natural-language safety contract, its translated formal specification and constraints, 
the crate's related source code, 
the generated PoC, 
and the symbolic execution traces.

\boldparagraph{Experimental Settings.}
We run all experiments on a machine with a 2.90\,GHz Intel Core
i7-10700 CPU, 64\,GB of memory, and Ubuntu 24.04.
We set a 300-second time limit for checking each safety contract at each unsafe call. 
During symbolic execution, we limit each loop to two iterations. 

\begin{table*}[tp]
\centering
\begingroup
\newcommand{\tpfp}[2]{$#1_{\!#2}$}
\setstretch{1}
\footnotesize
\mycaption{tab:results}
{Violation detection results.}
{\textit{($x_y$: $x$ true positives and $y$ false positives. -: both true and false positives are zero.)}}
\vspace{-0.1in}
\setlength{\tabcolsep}{1pt}
\renewcommand{\arraystretch}{1.0}

\begin{tabularx}{0.96\linewidth}{|l|*{9}{>{\centering\arraybackslash}X|}}
\hline
\multicolumn{1}{|c|}{\multirow{2}{*}{\textbf{Crate Category}}}
& \multicolumn{6}{c|}{\textbf{Static analysis tools}}
& \multicolumn{2}{c|}{\textbf{LLM-based tools}}
& \multirow{2}{*}{\textbf{\Tool{}}} \\
\cline{2-9}
& \textbf{LockBud}
& \textbf{Prusti}
& \textbf{Rudra}
& \textbf{MIRAI}
& \textbf{MirChecker}
& \textbf{CULPA}
& \textbf{Safe4U}
& \textbf{Claude}
& \\
\hline\hline
\textbf{Data structures}
& - & - & \tpfp{6}{3} & \tpfp{2}{35}
& \tpfp{3}{2} & \tpfp{3}{6} & \tpfp{9}{1}
& \tpfp{14}{1} & \tpfp{43}{0} \\
\hline
\textbf{Systems}
& - & - & - & \tpfp{1}{4}
& \tpfp{1}{0} & \tpfp{7}{5} & \tpfp{14}{0}
& \tpfp{31}{0} & \tpfp{26}{0} \\
\hline
\textbf{Crypto/blockchain}
& - & - & - & -
& \tpfp{1}{0} & \tpfp{27}{24} & \tpfp{39}{5}
& \tpfp{61}{0} & \tpfp{70}{0} \\
\hline
\textbf{Data parsing}
& - & - & \tpfp{0}{14} & \tpfp{1}{30}
& - & \tpfp{9}{21} & \tpfp{27}{7}
& \tpfp{8}{0} & \tpfp{15}{0} \\
\hline
\textbf{Graphics}
& - & - & - & -
& \tpfp{1}{0} & \tpfp{2}{4} & \tpfp{15}{2}
& \tpfp{4}{0} & \tpfp{11}{0} \\
\hline
\textbf{Computing}
& - & - & - & -
& \tpfp{4}{0} & \tpfp{1}{1} & \tpfp{5}{2}
& \tpfp{3}{0} & \tpfp{14}{0} \\
\hline\hline
\textbf{Total}
& $\mathbf{0_{0}}$ & $\mathbf{0_{0}}$
& $\mathbf{6_{17}}$
& $\mathbf{4_{69}}$
& $\mathbf{10_{2}}$
& $\mathbf{49_{61}}$
& $\mathbf{109_{17}}$
& $\mathbf{121_{1}}$
& $\mathbf{179_{0}}$ \\
\hline
\end{tabularx}
\endgroup
\end{table*}

\subsection{Bug Detection in the Wild}
\label{sec:effectiveness}

As Table~\ref{tab:results} shows, \Tool{} detects 179
safety-contract violations for the 30 crates and reports no false positives, 
demonstrating \emph{\Tool{}'s effectiveness in detecting violations of safety
contracts for Rust's unsafe standard library functions.}

We report 172 violations to crate maintainers, who have fixed 57 and
confirmed another 57. We do not report the remaining seven 
because the
repositories are archived or closed, or the programmers have already fixed the bugs.
We also report the fixed and confirmed violations to RustSec~\cite{rustsecdb}, 
grouping them by crate as required.
RustSec has accepted 33 violations under nine advisory
IDs.
The fixes and advisories 
demonstrate \emph{the practical impact of \Tool{}’s findings.}

\Tool{} detects safety-contract violations in 28 out of 30 crates.
It finds the most violations (20) in \texttt{rust-crypto} 
and exactly one violation in each of six crates.
As Table~\ref{tab:results} shows, the violations span all categories, 
with crypto/blockchain accounting for the most.
These findings suggest that \emph{safety-contract 
violations are widespread in third-party Rust crates.}

\underline{\emph{Violated safety contracts.}}
Of the 179 violations, 127 are for calls to unsafe APIs in
\texttt{library/core}, 49 in \texttt{library/std}, and three in
\texttt{library/alloc}. 
These 179 violations span 43 distinct safety contracts across 26 APIs.
We group the contracts into three
categories: memory allocation and deallocation (8 contracts,
15 violations), memory initialization (7 contracts, 46 violations), and
memory access (28 contracts, 118 violations). 
Figure~\ref{fig:dup-example} shows a memory access violation in which the
unsafe call can write past the end of the allocation.
Figure~\ref{fig:de-example} shows a deallocation violation.
The unsafe \texttt{dealloc()} method on line 3 requires 
the original allocation's layout, 
but the safe public wrapper accepts a caller-supplied
layout and passes it to the method unchecked.

\underline{\emph{Call sequence exploration.}}
Analyzing the function containing the
unsafe call is enough for \Tool{} to identify 104 of the 179 violations.
For the remaining 75,
\Tool{} must find a sequence of safe operations that sets the required field values before the enclosing function is called. 
We examine the sequences for the second group.
Of these, 75 call a constructor, 27 modify a public field or a public
prefix of a field path, two update a field through a returned mutable
reference, and five call a method that modifies instance fields.
These categories overlap, and their
counts depend on search order when several operations can update the same
field. Section~\ref{sec:ablation} further evaluates each operation type's
contribution to detection.

\begin{figure}[!t]
\begin{lstlisting}[
style=ruklee-example,
basicstyle=\ttfamily\scriptsize,
framexrightmargin=-0.05in,
keepspaces=true
]
unsafe impl GlobalAlloc for HugePageAllocator { ... }
pub fn dealloc(p: *mut u8, layout: Layout) {
  unsafe { HugePageAllocator.dealloc(p, layout) }
}
\end{lstlisting}
\vspace{-0.1in}
\mycaption{fig:de-example}{A violation of the safety contract for \texttt{GlobalAlloc:: dealloc()}. }
{\textit{(The layout passed to \texttt{dealloc()} may differ from the one used for allocation.)}
}
\end{figure}

\underline{\emph{LLM results.}}
We separately inspect the three components of \Tool{} that use LLMs.

For contract extraction, the LLM identifies 1,142 natural-language
safety contracts. Of these, 1,136 are valid and six are false positives.
Four arise from documentation for unsafe functions that take ownership
of their arguments. The documentation describes consuming the arguments
as typical use. The LLM infers that consumption is optional and treats
this as a safety contract, although it imposes no obligation on callers.
In the other two cases, the LLM assigns a trait implementer's obligation
to callers of a trait method.

\Tool{} formalizes 388 contracts, 386 correctly. The two errors translate
alignment requirements into readability checks already required by other
contracts of the same function, so neither produces false positives. The remaining 754 fall
outside the DSL's scope, including all six extraction false positives,
which therefore do not affect the results.

\Tool{} attempts to generate a PoC for 223 call sequences and
succeeds for 179 within three attempts. We inspect the
remaining 44 sequences and can manually write PoCs for 21. 
These 21 violations
are missed by \Tool{}.

\underline{\emph{Time and monetary costs.}}
A full run of \Tool{} on all 30 crates takes 28.60 hours.
Contract extraction, DSL translation, and constraint generation take
0.32, 0.48, and 0.01 hours, respectively. Single-function symbolic
execution takes 22.69 hours, exploring safe operations takes 1.73 hours,
and PoC generation takes 3.37 hours.
LLM usage costs \$13.67 in total, including \$1.03 for extraction,
\$1.75 for translation, and \$10.89 for violation validation.
\Tool{} extracts and translates contracts once and reuses them across crates.
Overall, \Tool{} incurs moderate costs in both time and money.

\boldparagraph{Answer to Effectiveness.}
\emph{\Tool{} effectively detects various types of safety-contract violations in Rust library crates.}

\subsection{Comparison with baselines}
\label{sec:advancement}

\boldparagraph{Methodology.}
We compare \Tool{} with six static analysis tools
(LockBud~\cite{lockbud}, Prusti~\cite{astrauskas2022prusti},
Rudra~\cite{bae2021rudra}, MIRAI~\cite{mirai},
MirChecker~\cite{mirchecker}, and CULPA~\cite{chen2026culpa}), an LLM-based tool, Safe4U~\cite{li2025issta}, and a standalone LLM,
Claude Sonnet 5.5~\cite{claude-sonnet}.
We run Safe4U with GPT-5.4 mini at medium reasoning effort.
For each crate, we give Claude a separate Ubuntu 24.04 Docker container
with source code for the crate and the three standard library directories.
We ask Claude to report calls in the crate that violate the safety contracts
of unsafe functions defined in the standard library directories. We allow local tools (\eg, \texttt{grep}, \texttt{glob}) but disable web search because
we may have reported some violations before the experiment.

We run all baselines on the 30 crates and compare their
true-positive and false-positive counts with those of \Tool{}.
Because the baselines target different bug types, we review every report
and count confirmed bugs regardless of their root cause.

\boldparagraph{Experimental Results.}
As shown in Table~\ref{tab:results}, 
\Tool{} detects more 
bugs than each baseline. 
Claude detects 121 bugs, the highest count among the baselines, 
but far fewer than the 179 that \Tool{} detects.
Moreover, \Tool{} reports no false positives, 
whereas every baseline that 
detects bugs also reports false positives.

\textit{LockBud}~\cite{lockbud} uses code-pattern matching to detect deadlocks, atomicity violations, use-after-free bugs, invalid frees,
and potential panic sites. 
It does not report anything when analyzing the 30 crates.


\textit{Prusti}~\cite{astrauskas2022prusti} uses programmer-written
annotations to verify properties of Rust programs. 
We run Prusti with
its default settings that detect integer overflows and panics.
Like LockBud, it produces no reports on the 30 crates.

\textit{Rudra}~\cite{bae2021rudra} combines analyses of Rust's
HIR and MIR to detect panic safety bugs, higher-order invariant violations,
and \texttt{Send}/\texttt{Sync} variance bugs.
It finds six \texttt{Send}/\texttt{Sync} variance bugs that \Tool{}
cannot detect.
Rudra also reports 17 false positives. In 14 cases, it treats borrowed
values as owned and expects the analyzed functions to drop them during
panic unwinding. The functions only borrow these values, so leaving
them undropped is correct. In two cases, Rudra overlooks safeguards
that prevent invalid deallocation during unwinding. The remaining
false positive stems from Rudra's limited support for arrays. 

MIRAI~\cite{mirai} performs abstract interpretation 
and function summarization on Rust MIR
and detects potential panics and memory errors. 
It finds four bugs outside \Tool{}'s scope: 
two unsigned subtraction underflows and two addition overflows. In three cases, callers can set public struct fields to arbitrary values to trigger the bugs. 
In the fourth, each call to a public 
function increments a counter by one, so repeated calls 
can eventually cause it to overflow.
MIRAI also reports 69 false positives because it misses algorithmic safeguards or program semantics that rule out the potential errors.

\textit{MirChecker}~\cite{mirchecker} tracks numeric and symbolic information
in MIR to detect potential panics and memory errors. It finds ten real bugs.
Six involve unchecked arguments used in memory accesses or pointer arithmetic.
In the other four, the checks depend on public struct fields that users can
modify to bypass them. \Tool{} detects all ten.
MirChecker also reports two false positives. It flags a possible division by
zero despite a constant nonzero divisor and an out-of-bounds write despite a
check that keeps the write within bounds.

\textit{CULPA}~\cite{chen2026culpa} uses 228 expert-written specifications
to detect memory-safety bugs reachable through public APIs. It accounts
for safeguards established by constructors but does not explore call sequences
of public safe APIs, which limits its coverage. CULPA detects 49 bugs,
fewer than \Tool{}. Of these, \Tool{} detects 36. The remaining 13 fall outside the 
targeted safety
contracts or go undetected due to timeouts, failed PoC generation, or
incomplete macro handling that hides unsafe call sites.
CULPA reports 61 false positives. In 33 cases, it fails to recognize that
the code already satisfies the contract (\eg, through existing
safeguards). In the other 28, it imposes unnecessary requirements
(\eg, pointer alignment for \texttt{ptr::read\_unaligned()}).

\textit{Safe4U}~\cite{li2025issta} uses examples and counterexamples
to guide an LLM in checking whether safe crate APIs soundly encapsulate unsafe calls.
Safe4U finds 109 violations.
It shares 73 findings with \Tool{} and finds 36 that \Tool{} misses.
It reports 17 false positives, all resulting 
from overlooking existing safety checks.

\textit{Claude}~\cite{claude-sonnet} finds 121 violations, the most
among the baselines. \Tool{} also finds 77 and misses 44. As with CULPA,
the violations that Safe4U or Claude detects but \Tool{} misses either fall
outside the targeted contracts or go undetected due to timeouts, failed
PoC generation, or missed call sites in macros. Claude also reports one
false positive in a trait method, but only a client that uses unsafe code
in its trait implementation can 
trigger
the reported violation.

\boldparagraph{Answer to Advancement.}
\emph{\Tool{} detects more violations than any individual baseline and reports no false positives in our evaluation, making it an effective complement to existing Rust bug detection techniques.}

\subsection{Contribution of Individual Components}
\label{sec:ablation}

\boldparagraph{Methodology.}
We compare \Tool{} with seven ablation variants on the
30 crates. Each variant disables one component or field update method.
\textcircled{1} \textit{Without contract extraction.}
A single prompt asks the LLM to identify safety contracts in the input
Rust source file and translate them into the DSL.
\textcircled{2} \textit{Without DSL translation.}
The LLM generates constraints directly from natural-language safety contracts.
\textcircled{3} \textit{Without call-sequence exploration.}
After symbolically executing the function containing the target unsafe call,
we keep only cases whose path and violation constraints are jointly
satisfiable. For each such case, we ask the LLM to generate a PoC
without providing any call sequence.
\textcircled{4}--\textcircled{7} \textit{Without one field update method.}
Each variant disables one field update method during call sequence exploration:
writing to a public field
or a public prefix, calling a constructor, calling a method
mutating the field, or writing through a returned mutable reference.

\begin{figure}[t]
\centering
\includegraphics[width=\columnwidth]{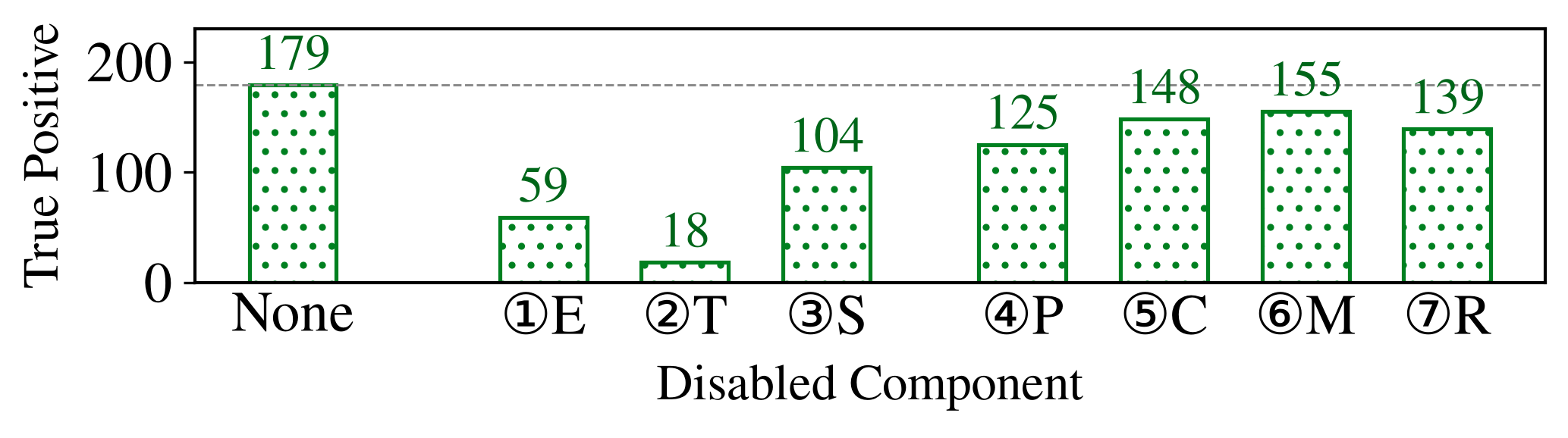}
\vspace{-0.3in}
\mycaption{fig:ablation}
{Ablation results.}
{\textit{(E: contract extraction, T: DSL translation, S: call-sequence exploration, P: public field, C: constructors, M: methods, and R: returned mutable reference.)}}
\vspace{-0.2in}
\end{figure}

\boldparagraph{Experimental Results.}
Because we report only violations confirmed by a PoC, no variant reports
a false positive. Figure~\ref{fig:ablation} shows that disabling any
component reduces the number of true positives. Disabling
contract extraction or DSL translation yields fewer constraints, reducing
detections from 179 to 59 and 18, respectively. Without call-sequence
exploration, \Tool{} finds only the 104 violations for which the function
containing the unsafe call 
provides enough context to generate a PoC.
Each field update method also contributes. Disabling writes to public
fields or prefixes, constructor calls, calls to field-modifying methods,
or writes through returned mutable references reduces the count to 125,
148, 155, and 139, respectively. In each case, the remaining methods
either cannot reach some field states needed to trigger violations or
require more time than the search limit allows.

\boldparagraph{Answer to Rationality.}
\emph{Each component and field-update method plays a distinct role in \Tool{}'s  effectiveness.}

\section{Limitations and Discussion}
\label{sec:diss}

Our evaluation shows that some safety contracts fall outside the DSL's
current scope. Supporting them may require new DSL constructs and
corresponding analyses. Even when the DSL can express a contract,
\Tool{} may miss a violation if the search times out before finding a
call sequence that triggers it or if PoC generation fails. In future
work, we plan to extend the DSL and its analyses, improve call-sequence
search and PoC generation, and explore ways to generate fixes for
contract violations.

We evaluate \Tool{} using safety contracts of unsafe functions in Rust’s
standard library, where safety requirements are generally well documented.
For unsafe functions in other libraries, incomplete or ambiguous
documentation may lead \Tool{} to extract incomplete or incorrect
contracts. We plan to explore how to infer safety requirements from
function implementations and use them to improve contract documentation.
We also plan to evaluate \Tool{} on more crates and investigate how to extend it to other languages.

\section{Related Work}
\label{sec:relate}

\noindent{\textbf{Static analysis.}}
Researchers have built various static techniques to detect memory bugs in Rust programs.
Some encode known bug
patterns or simple memory-access models directly in the tool~\cite{bae2021rudra,cui2023safedrop,li2026pincer, mirchecker, chen2025typepulse,zhuang2026derust}.
Some are more extensible and let users write specifications to 
specify required behavior or error
conditions~\cite{ayoun2026soteria,delmas2026kani, jung2026miri}. 
Because writing specifications takes
time and expertise, some techniques generate them from unit
tests~\cite{wang2026harnessllm} or natural-language descriptions~\cite{chen2026culpa}.
Others generate client programs for whole-program verification of
library crates~\cite{toman2015crust,li2026varies,carrott2025ruxt}.
These approaches have limited effectiveness in detecting safety-contract
violations in Rust crates.
Detecting the violations requires combining two capabilities:
automatically formalizing unsafe functions' contracts
and exploring sequences of safe client calls that can violate them.


\noindent{\textbf{Dynamic techniques}} detect memory bugs 
that escape Rust's compiler
checks at runtime. Like \Tool{}, some target library crates, with type
information~\cite{jiang2021rulf,cheng2025rug,zhang2026rustgtc} or
data-flow analysis~\cite{xu2024rpg,yin2024fries,takashima2024crabtree,androutsopoulos2026deepsurf}
to guide fuzzing harness generation. Others fuzz whole applications.
For example, RustGo skips paths that the compiler guarantees are memory-safe to
reduce fuzzing effort~\cite{yu2026rustgo}.
Fuzzers often use sanitizers such as AddressSanitizer~\cite{addrsani} to
detect memory errors at runtime. Sanitizer checks can be costly, so
some techniques remove checks made redundant by Rust's safety guarantees~\cite{kim2026runasan,braunsdorf2026safeffi}. 
Overall, 
dynamic testing requires a concrete calling context and an input that together trigger the bug. A library crate alone may provide neither.
Some safety-contract violations cause
no visible failure and escape existing sanitizers. Writing runtime
checks for such violations requires substantial manual effort.

\noindent{\textbf{LLM-based techniques}} draw on LLMs’ ability to understand both code
and natural language to check Rust code against the safety contracts of
unsafe functions. To improve accuracy, researchers give the model
additional context. Safe4U provides violation categories and examples
for each~\cite{li2025issta}. SafeDep provides static analysis results
that identify methods accessing the same fields~\cite{SafeDep}.
Because the model's reasoning is difficult to inspect or control, it is
inevitable for both techniques to report false positives and
miss real violations.

\section{Conclusions}
\label{sec:con}

This paper presents \Tool{}, an automated tool that detects cases where
safe APIs in Rust crates fail to uphold the safety contracts of
the unsafe functions they call. \Tool{} uses a DSL to formalize
natural-language contracts into a checkable form. It then applies
field-dependence-guided compositional symbolic execution to find sequences
of safe client operations that violate the contracts.
\Tool{} finds 179 violations of safety
contracts for Rust standard library unsafe functions, 
demonstrating its practical effectiveness. 
We plan to
extend \Tool{} to cover more safety contracts and automatically generate fixes for its detected violations.

\FloatBarrier
\bibliographystyle{plain}
\bibliography{rust}
\end{document}